\documentclass[journal,10pt,twoside]{IEEEtran}
\usepackage{amsmath,amssymb,amsfonts,mathtools}
\usepackage{graphicx,cite,booktabs,array}
\usepackage{url}
\newtheorem{theorem}{Theorem}
\newtheorem{proposition}{Proposition}

\newtheorem{remark}{Remark}
\newcommand{\R}{\mathbb R}
\newcommand{\diag}{\operatorname{diag}}
\newcommand{\tr}{\mathsf T}

\newcommand{\col}{\operatorname{col}}

\newcommand{\D}{\mathcal D}
\newcommand{\calM}{\mathcal M}

\allowdisplaybreaks

\begin{document}
\title{Adaptive Interconnection and Damping Assignment for a Class of UAVs}
\author{M.~Reza~J.~Harandi%
}
\maketitle

\begin{abstract}
An explicit interconnection and damping assignment passivity-based control (IDA-PBC) design is developed for six-degree-of-freedom, four-input unmanned aerial vehicles. A potential-shaping obstruction is first established: retaining the original inertia cannot yield a strict full-pose energy minimum at prescribed hover. A configuration-dependent desired inertia, a skew-symmetric interconnection, and an integrable shaped potential overcome this obstruction by solving both matching equations exactly. Nominal and adaptive regulation are then investigated for unknown mass and diagonal rotational inertia, with and without translational viscous drag. For positive, bounded but uncertain drag, an explicit damping-gain condition and a fully nonlinear strict Lyapunov estimate support direct mass-and-inertia adaptation. More significantly, in the drag-free case a composite passivity/prediction-error adaptive law recovers the nominal IDA-PBC accelerations on the zero-dissipation invariant set, establishing local asymptotic regulation with all these dynamic parameters unknown. The latter proof uses the original shaped Hamiltonian, exact filtered regressions, and nonlinear LaSalle invariance; it requires neither acceleration sensing, linearization, nor an externally imposed persistent-excitation condition. Numerical simulations using measured mass and inertia data from a laboratory quadrotor illustrate known-parameter and direct-adaptive stabilization under representative translational viscous drag; the drag-free composite extension is established analytically but is not simulated in this study.
\end{abstract}

\section{Introduction}
Full-pose stabilization of a six-degree-of-freedom vehicle driven by one thrust and three torque channels is intrinsically underactuated. Unlike cascaded position--attitude designs, IDA-PBC seeks an energy minimum in the complete configuration space by assigning both the kinetic and potential energy of the closed-loop dynamics \cite{ortega2002stabilization,mattioni2025digital}. Solving the corresponding matching partial differential equations (PDEs) explicitly is difficult for systems with two unactuated translational directions \cite{viola2007,harandi2021}.

Recent UAV studies in \emph{IEEE Transactions on Industrial Informatics} address adaptive collaborative aerial transportation and uncertain aerodynamic effects \cite{zhang2025collaborative}, as well as safety-critical quadrotor control under actuator faults and output constraints \cite{li2026safety}. A recent \emph{Automatica} contribution treats prescribed-performance control for underactuated UAVs with unknown mass using an adaptive framework \cite{kong2026twolayer}. These developments address related but distinct control objectives and do not replace the exact matching construction pursued here.

The central matching construction in this manuscript retains the two essential results of the preceding manuscript: a no-go proposition for potential shaping with unchanged inertia and a constructive, configuration-dependent desired inertia and interconnection that solve both matching equations. This is distinguished from potential-only constructions, including ``Energy Shaping Control in Underactuated Robot Systems With Underactuation Degree Two'' and the related energy-shaping study \cite{harandi2023stabilization}, and from approaches to aerial physical interaction \cite{yuksel2019}. The present archival development investigates how these exact matching solutions can be retained when the mass and the rotational moments of inertia are unknown. In particular, we separate the drag-assisted case from the drag-free case rather than tacitly using an unverified strict-dissipation assumption. The importance of physical damping in kinetic-energy-shaping designs is well known \cite{gomez2004damping}. Related adaptive total-energy-shaping techniques have also been considered in \cite{harandi2024adaptive}.

To the best of our knowledge, the constructive step is the first explicit simultaneous solution of the kinetic and potential matching equations, within the standard IDA-PBC formulation, for the considered class of four-input six-DOF UAVs, with a nondegenerate full-pose hover-energy minimum. The adaptive analysis is added without weakening this original matching result. In particular, the drag-free composite extension preserves the nominal assigned Hamiltonian exactly, while overcoming the detectability obstruction that appears in purely passivity-output-based direct mass adaptation.

The contribution of the present development is organized as follows. Section~II formulates the physical and normalized models and distinguishes known quantities from uncertain dynamic parameters. Section~III provides the matching obstruction and constructive IDA-PBC design. Sections~IV and~V establish nominal and adaptive local stabilization with translational viscous drag through direct nonlinear energy estimates. Section~VI treats the drag-free system, preserving the original nonlinear nominal invariance proof and developing a detailed composite adaptive theorem for unknown mass and diagonal inertia. Section~VII presents reproducible known-parameter and direct-adaptive simulations with literature-based physical data and positive translational viscous drag.

\section{Mechanical Model and Normalized Formulation}
\subsection{Physical dynamics and the scope of uncertainty}
Let $r=[x,y,z]^\tr\in\R^3$ denote inertial position, $\eta=[\phi,\theta,\psi]^\tr$ the roll--pitch--yaw Euler angles, and $\omega\in\R^3$ the angular velocity resolved in body coordinates. The physical rigid-body equations considered here are
\begin{subequations}\label{eq:physical}
\begin{align}
 m\ddot r+f_v\dot r&=-mg e_3+Tb(\eta),\label{eq:physical_r}\\
 J\dot\omega+\omega\times J\omega&=\tau,\label{eq:physical_o}\\
 \dot\eta&=E(\eta)\omega,\label{eq:physical_kin}
\end{align}
\end{subequations}
where $m>0$ is constant mass, $f_v\ge0$ is an isotropic constant viscous translational-drag coefficient, $J=J^\tr\succ0$ is the constant body inertia, $T$ is commanded thrust, and $\tau$ is commanded body torque. The disturbance-free idealized actuator model assumes that commanded thrust and torque are realized exactly. Unless explicitly stated otherwise, angular drag, aerodynamic cross-coupling, actuator saturation, and time variation in $m,J,f_v$ are outside the mathematical model. The same derivation extends to vehicles admitting this four-input rigid-body representation locally.

Write $s_\alpha=\sin\alpha$, $c_\alpha=\cos\alpha$ and
\begin{equation}\label{eq:b}
 b(\eta)=\begin{bmatrix}
 s_\phi s_\psi+c_\phi s_\theta c_\psi\\
 c_\phi s_\theta s_\psi-s_\phi c_\psi\\
 c_\phi c_\theta
 \end{bmatrix},\qquad b^\tr b=1.
\end{equation}
For the standard $ZYX$ roll--pitch--yaw convention used in \eqref{eq:b}, the Euler-rate map is
\begin{equation}\label{eq:E}
 E(\eta)=\begin{bmatrix}
 1&s_\phi\tan\theta&c_\phi\tan\theta\\
 0&c_\phi&-s_\phi\\
 0&s_\phi\sec\theta&c_\phi\sec\theta
 \end{bmatrix}.
\end{equation}
This map is smooth and invertible for $|\theta|<\pi/2$. The desired equilibrium is
\begin{equation}\label{eq:qd}
 q_d=\col(r_d,0,0,\psi_d),\qquad q=\col(r,\eta).
\end{equation}
At this equilibrium $b=e_3$, $\omega=0$, and $T=mg$.

When $J$ is known, the exact partial feedback linearization
\begin{equation}\label{eq:PFL}
 \tau=\omega\times J\omega+J E^{-1}(\eta)
 \left[\bar\tau-\dot E(\eta)\omega\right]
\end{equation}
produces $\ddot\eta=\bar\tau$. We emphasize that this transformation is \emph{not} directly implementable with an unknown $J$; its adaptive replacement is developed in Section~V.

Define
\begin{align}
 \beta&=\frac{f_v}{m},\quad w=\frac{T}{m},\quad
 P=\diag(I_3,0_3),\nonumber\\
 G(q)&=\begin{bmatrix}b(\eta)&0_{3\times3}\\0_{3\times1}&I_3\end{bmatrix}.
 \label{eq:normalized}
\end{align}
In the exactly normalized coordinates, with $p=\dot q$ and $u_n=\col(w,\bar\tau)$, the equations are
\begin{equation}\label{eq:plant_normalized}
 \dot q=p,\qquad
 \dot p=-\nabla V(q)-\beta Pp+G(q)u_n,
 \qquad V(q)=gz.
\end{equation}
The mass does not appear in the \emph{normalized matching equations}. It remains unknown in the \emph{physical thrust conversion} $T=mw$; the unknown $J$ similarly affects the physical torque realization. This separation is essential: it is not assumed that the ideal normalized control inputs can be applied when $m$ and $J$ are unknown.

For the nominal drag-assisted analysis, assume the unknown but constant drag ratio satisfies
\begin{equation}\label{eq:beta_bounds}
 0<\underline\beta\le\beta\le\overline\beta<\infty.
\end{equation}
Only these bounds are used in gain selection and the proof; exact knowledge of $f_v$ or $\beta$ is not needed in the controller. Section~VI separately considers $f_v=0$.

\subsection{Ideal IDA-PBC equations}
Let $H_0(q,p)=\frac12p^\tr p+V(q)$ and assign
\begin{equation}\label{eq:Hd}
 H_d(q,p)=\frac12p^\tr M_d^{-1}(q)p+V_d(q),
 \qquad v=M_d^{-1}(q)p.
\end{equation}
A left annihilator of $G$ is $G^\perp=[N,0_{2\times3}]$, with
\begin{equation}\label{eq:N}
 N=\begin{bmatrix}b_3&0&-b_1\\0&b_3&-b_2\end{bmatrix},
 \qquad NG=\mathbf0.
\end{equation}
For the drag-free \emph{matching design}, the standard kinetic and potential matching equations become
\begin{subequations}\label{eq:matching}
\begin{align}
 G^\perp\left[-M_d\nabla_q(p^\tr M_d^{-1}p)
       +2J_2v\right]&=0,\label{eq:kin}\\
 G^\perp\left[\nabla V-M_d\nabla V_d\right]&=0,\label{eq:pot}
\end{align}
\end{subequations}
where $M_d=M_d^\tr\succ0$ and $J_2=-J_2^\tr$ are to be designed. The normalized IDA-PBC feedback is
\begin{align}
 u^*(q,p)&=G^\dagger\left[\nabla_qH_0-M_d\nabla_qH_d+J_2v\right]
   -K_vG^\tr v,\nonumber\\
 G^\dagger&=(G^\tr G)^{-1}G^\tr.
 \label{eq:u_star}
\end{align}
where $K_v=\diag(k_T,K_\tau)\succ0$. The components of $u^*$ are denoted by $w^*$ and $\bar\tau^*$.

If $\beta=0$ and the normalized inputs are realized exactly, the closed-loop equations are
\begin{align}
\begin{bmatrix}\dot q\\\dot p\end{bmatrix}
 &=\begin{bmatrix}0&M_d\\-M_d&J_2-GK_vG^\tr\end{bmatrix}
 \begin{bmatrix}\nabla_qH_d\\v\end{bmatrix},\nonumber\\
 \dot H_d&=-v^\tr GK_vG^\tr v.
 \label{eq:ideal_PH}
\end{align}
When physical translational drag is present but is deliberately not canceled, $\dot p$ in \eqref{eq:ideal_PH} acquires $-\beta Pp=-\beta PM_dv$; Section~IV shows when this preserves strict dissipation.

\section{Matching Obstruction and Explicit Energy Shaping}
\subsection{No-go result for unchanged inertia}
\begin{proposition}\label{prop:nogo}
With normalized kinetic inertia $I_6$, let $M_d=I_6$. No differentiable solution of \eqref{eq:pot} can have a strict local minimum at the prescribed hover pose $q_d$. If the solution is $C^2$ and stationary at $q_d$, its Hessian there is indefinite.
\end{proposition}
\begin{IEEEproof}
Since $G^\perp(\nabla V-\nabla V_d)=0$, one has $\nabla_rV_d=ge_3+\lambda(q)b$. For $\phi=\theta=0$ the thrust vector satisfies $b=e_3$, and consequently $\partial_xV_d=\partial_yV_d=0$ for every $r$ in a neighborhood of $r_d$. Hence $V_d$ is constant along nearby horizontal displacements and cannot possess a strict full-pose minimum. If $V_d$ is $C^2$, stationarity at hover requires $\lambda(q_d)=-g$. With $h=b_\theta(q_d)=[\cos\psi_d,\sin\psi_d,0]^\tr$, the Hessian on the two-dimensional subspace spanned by horizontal displacement along $h$ and pitch variation equals
\begin{equation}\label{eq:indef}
 \begin{bmatrix}0&-g\\-g&\ell\end{bmatrix}
\end{equation}
for some $\ell\in\R$. Its determinant is $-g^2<0$, proving indefiniteness.
\end{IEEEproof}

In particular, the determinant test \eqref{eq:indef} applies to any $C^2$ potential-only IDA-PBC construction retaining the original inertia and claiming a stationary full-pose hover minimum. As observed in the original version of this manuscript, this obstruction calls into question the stated positive-definiteness of the potential Hessian reported after (32) in the work entitled ``Energy Shaping Control in Underactuated Robot Systems With Underactuation Degree Two'' for the corresponding model.

\subsection{Constructive solution of both matching equations}
\begin{theorem}[Explicit solution of the matching equations]\label{th:matching}
	{Consider the normalized four-input model \eqref{eq:plant_normalized} near the prescribed hover equilibrium $q_d$.} Choose
	$a,d,k,K_x,K_y,K_z,K_\psi>0$, and set
	$c=a$, $K=\diag(K_x,K_y,K_z)\succ0$ and
	$\xi_d=r_d+(c/k)e_3$. {Here, a subscript
	$\alpha\in\{\phi,\theta,\psi\}$ denotes partial
	differentiation with respect to $\alpha$.} Define
	\begin{equation}\label{eq:calM}
		\mathcal M=-k[\,b_\phi, \sec^2\!\phi\,b_\theta, 0_{3\times1}\,], \;\;	M_d=\begin{bmatrix}
			aI_3&\mathcal M\\ \mathcal M^\tr&\frac{\mathcal M^\tr \mathcal M+adI_3}{a}
		\end{bmatrix}.
	\end{equation}
	{Partition $\tilde p=[\tilde p_{\mathrm{lin}}^\tr,\tilde p_{\mathrm{ang}}^\tr]^\tr$, with $\tilde p_{\mathrm{lin}},\tilde p_{\mathrm{ang}}\in\R^3$, and let $\tilde p_5=(\tilde p_{\mathrm{ang}})_2$. Define}
	\begin{align}
\mathcal J&=\left[
\mathcal M_\phi^\tr \tilde p_{\mathrm{lin}},
\mathcal M_\theta^\tr \tilde p_{\mathrm{lin}},
\mathcal M_\psi^\tr \tilde p_{\mathrm{lin}}\right]^\tr,\nonumber\\
\rho&=\left[\frac{2k^2\sin\phi}{a\cos^3\!\phi},0,0\right]^\tr.
\label{eq:calJ}
\end{align}
	\begin{equation}\label{eq:J}
		J_2=\begin{bmatrix}0&J_{r\eta}\\-J_{r\eta}^\tr&0\end{bmatrix},\quad
		J_{r\eta}=-\mathcal M\mathcal J-\tfrac12\mathcal M\rho \tilde p_5e_2^\tr.
	\end{equation}
	Finally, with $\xi=r+(c/k)b$, define 
	\begin{equation}\label{eq:Vd}
	V_d(q)=\frac{g}{k}(1-b_3)
			+\frac12(\xi-\xi_d)^\tr K(\xi-\xi_d)
			+\frac{K_\psi}{2}(\psi-\psi_d)^2.
	\end{equation}
For $|\phi|,|\theta|<\pi/2$, the proposed
$M_d$, $J_2$, and $V_d$ satisfy both matching
equations \eqref{eq:kin}--\eqref{eq:pot}.
{Moreover, $M_d\succ0$, $\nabla V_d(q_d)=0$, and
$\nabla^2V_d(q_d)\succ0$.}
\end{theorem}
\begin{IEEEproof}
\emph{Positive-definiteness of desired inertia matrix:}
Since $b^\tr b_\phi=b^\tr b_\theta=0$ and
$b_\phi^\tr b_\theta=0$, the coupling block satisfies
\begin{equation}\label{eq:calMorth}
 b^\tr \mathcal M=0,\qquad
 \mathcal M^\tr \mathcal M=k^2\diag(1,\sec^2\!\phi,0).
\end{equation}
The Schur complement of $aI_3$ in \eqref{eq:calM}
is $dI_3\succ0$, hence $M_d\succ0$.
For completeness, $\mathcal M$ is
\begin{equation}\label{eq:calMexplicit}
 {\mathcal M}={k}\begin{bmatrix}
 s_\phi s_\theta c_\psi-c_\phi s_\psi&-c_\theta c_\psi/c_\phi&0\\
 s_\phi s_\theta s_\psi+c_\phi c_\psi&-c_\theta s_\psi/c_\phi&0\\
 s_\phi c_\theta&s_\theta/c_\phi&0
 \end{bmatrix}.
\end{equation}
{Consequently, both $\mathcal M$ and $M_d$
	are smooth for
	$|\phi|<\pi/2$.}

\emph{Kinetic matching:}
Since the normalized kinetic inertia is $I_6$,
$\nabla_q(p^\tr p)=0$.
We first compute the gradient of the desired
kinetic energy. As $M_d$ depends only on $\eta$,
\begin{equation}\label{eq:Gammaalpha}
	\begin{aligned}
		&\nabla_q(p^\tr M_d^{-1}p)
		=-[0_{1\times3},\,\Gamma_\eta^\tr]^\tr,\\
	&	\Gamma_\eta
		=\left[\tilde p^\tr M_{d,\phi}\tilde p,\,
		\tilde p^\tr M_{d,\theta}\tilde p,\,
		\tilde p^\tr M_{d,\psi}\tilde p\right]^\tr
		=2\mathcal J\tilde p_{\mathrm{ang}}+\rho \tilde p_5^2.
	\end{aligned}
\end{equation}
Indeed, for $\alpha\in\{\phi,\theta,\psi\}$,
\begin{equation*}
	\begin{aligned}
		\tilde p^\tr M_{d,\alpha}\tilde p
		={}&2\tilde p_{\mathrm{lin}}^\tr \mathcal M_\alpha
		\tilde p_{\mathrm{ang}}
		+a^{-1}\tilde p_{\mathrm{ang}}^\tr
		(\mathcal M^\tr \mathcal M)_\alpha \tilde p_{\mathrm{ang}},
	\end{aligned}
\end{equation*}
where \eqref{eq:calMorth} yields the term
$\rho \tilde p_5^2$ in \eqref{eq:Gammaalpha}.
Next, premultiplying the gradient in
\eqref{eq:Gammaalpha} by $-M_d$ gives
\begin{equation*}
	-M_d\nabla_q(p^\tr M_d^{-1}p)
	=
	\begin{bmatrix}
		\mathcal M\Gamma_\eta\\
		(a^{-1}\mathcal M^\tr \mathcal M+dI_3)\Gamma_\eta
	\end{bmatrix}.
\end{equation*}
Hence, the first three components of this
term are $\mathcal M\Gamma_\eta$.
On the other hand, the translational block
of the interconnection term $2J_2\tilde p$ is
\begin{equation*}
	\begin{aligned}
		2J_{r\eta}\tilde p_{\mathrm{ang}}
		&=-2\mathcal M\mathcal J\tilde p_{\mathrm{ang}}
		-\mathcal M\rho \tilde p_5(e_2^\tr \tilde p_{\mathrm{ang}})\\
		&=-2\mathcal M\mathcal J\tilde p_{\mathrm{ang}}-\mathcal M\rho \tilde p_5^2=-\mathcal M\Gamma_\eta,
	\end{aligned}
\end{equation*}
where $e_2^\tr \tilde p_{\mathrm{ang}}=\tilde p_5$
and \eqref{eq:J} have been used.
Consequently,
\begin{equation}\label{eq:cancel}
	\mathcal M\Gamma_\eta+2J_{r\eta}\tilde p_{\mathrm{ang}}=0.
\end{equation}
Thus, the entire translational block of
the kinetic matching residual vanishes.
{Let $N=\left[\begin{smallmatrix}b_3&0&-b_1\\0&b_3&-b_2\end{smallmatrix}\right]$. Since $G^\perp=[N, 0_{2\times3}]$ and $Nb=0$,} the kinetic matching equation \eqref{eq:kin} is satisfied.

\emph{Potential matching:}
Near hover, $(b_1,b_2,\psi)$ form valid local
angular coordinates, with
$b_3=\sqrt{1-b_1^2-b_2^2}$.
Here, $\partial_{b_i}$ denotes differentiation
with respect to the local coordinate $b_i$.
Using the block structure of $M_d$,
\eqref{eq:pot} becomes
\begin{equation}\label{eq:potReduced}
	N(c\nabla_r V_d+\mathcal M\nabla_\eta V_d)
	=-g[b_1,b_2]^\tr,
\end{equation}
 Applying the chain rule
$\partial_\alpha V_d
=\sum_{i=1}^2(\partial_\alpha b_i)
\partial_{b_i}V_d$
for $\alpha\in\{\phi,\theta\}$ gives
\begin{equation*}
	\begin{aligned}
		\mathcal M\nabla_\eta V_d
		={}&-k(b_\phi b_\phi^\tr+
		\sec^2\!\phi\,b_\theta b_\theta^\tr)\times[\partial_{b_1}V_d,\,
		\partial_{b_2}V_d,\,0]^\tr.
	\end{aligned}
\end{equation*}
Using
$b_\phi b_\phi^\tr+
\sec^2\!\phi\,b_\theta b_\theta^\tr
=I_3-bb^\tr$
and $Nb=0$, we obtain
\begin{equation*}
	\begin{aligned}
		N\mathcal M\nabla_\eta V_d
		&=-kN(I_3-bb^\tr)
		[\partial_{b_1}V_d,\partial_{b_2}V_d,0]^\tr\\
		&=-kb_3[\partial_{b_1}V_d,
		\partial_{b_2}V_d]^\tr.
	\end{aligned}
\end{equation*}
Hence, the potential matching equations in (\ref{eq:potReduced}) reduce to
\begin{equation}\label{eq:fields}
	\begin{aligned}
		X_iV_d&=-g b_i,\\
		X_i&=c(b_3\partial_{r_i}-b_i\partial_z)
		-kb_3\partial_{b_i},\quad i=1,2,
	\end{aligned}
\end{equation}
where $r_1=x$ and $r_2=y$.
Their Lie bracket satisfies
\begin{equation*}
	[X_1,X_2]=\frac{k}{b_3}
	{(-b_2X_1+b_1X_2)},
\end{equation*}
so the characteristic distribution is Frobenius
integrable. 
Following the Pfaffian approach in
\cite{harandi2022solution}, we solve the
two PDEs in \eqref{eq:fields} separately.
Defining $\xi=r+(c/k)b$ and
$V_{d,p}=(g/k)(1-b_3)$, their solutions are
\begin{equation*}
\begin{aligned}
V_{d,1}&=V_{d,p}+\Phi_1(\xi,b_2,\psi),\\
V_{d,2}&=V_{d,p}+\Phi_2(\xi,b_1,\psi).
\end{aligned}
\end{equation*}
respectively,
where $\Phi_1$ and $\Phi_2$ are arbitrary smooth
functions. These follow from
$X_i\xi=X_i\psi=0$, $X_1b_2=X_2b_1=0$,
and $X_i b_3=kb_i$.
The common solution of both PDEs is therefore
\begin{equation}\label{eq:general}
	V_d=\frac{g}{k}(1-b_3)+\Phi(\xi,\psi),
\end{equation}
where $\Phi$ is an arbitrary smooth function.
Choosing
$\Phi=\frac12(\xi-\xi_d)^\tr K(\xi-\xi_d)
+\frac{K_\psi}{2}(\psi-\psi_d)^2$
recovers \eqref{eq:Vd}.

{\emph{Desired energy minimum:}}
At $q_d$, $b=e_3$, $\xi=\xi_d$, and
$\nabla V_d(q_d)=0$.
In the local coordinates
$\bar q=(r,b_1,b_2,\psi)$, let
$P_b=[I_2,\ 0_{2\times1}]^\tr
\in\mathbb R^{3\times2}$ and $\gamma=c/k$.
The desired-potential Hessian at hover is
\begin{equation}\label{eq:Hessiannew}
	\nabla_{\bar q}^2 V_d(\bar q_d)=
	\begin{bmatrix}
		K & \gamma KP_b & 0_{3\times1}\\
		\gamma P_b^\tr K &
		\gamma^2P_b^\tr KP_b+\frac{g}{k}I_2 &
		0_{2\times1}\\
		0_{1\times3} & 0_{1\times2} & K_\psi
	\end{bmatrix}.
\end{equation}
Its Schur complement with respect to $K$
is $\diag((g/k)I_2,K_\psi)\succ0$.
The nonsingular coordinate transformation at hover preserves the positive definiteness of the potential Hessian in the original coordinates. Combined with $M_d\succ0$, this guarantees a strict local minimum of $H_d$ at the desired hovering equilibrium.
\end{IEEEproof}

\section{Nominal Stabilization with Translational Viscous Drag}
\subsection{Exact dissipation identity}
Set $R=GK_vG^\tr$. For the controller \eqref{eq:u_star}, a physical vehicle with known $m,J$ and translational viscous drag implements $T=mw^*$ and \eqref{eq:PFL} with $\bar\tau=\bar\tau^*$. Its normalized dynamics are
\begin{equation}\label{eq:drag_PH}
 \dot q=M_dv,\qquad
 \dot p=-M_d\nabla_q H_d+(J_2-R)v-\beta PM_dv.
\end{equation}
The derivative of the \emph{unmodified} desired Hamiltonian is therefore \emph{exactly}
\begin{align}
 \dot H_d
 &=-v^\tr Rv-\beta v^\tr PM_dv\nonumber\\
 &=-v^\tr R_\mathrm{eff}(q,\beta)v,\label{eq:Hd_drag}\\[1mm]
 R_\mathrm{eff}&=R+\frac{\beta}{2}(PM_d+M_dP).\label{eq:Reff_def}
\end{align}
The cross terms in the second summand are not automatically nonnegative for arbitrary $M_d$. Thus merely adding physical damping to an energy-shaping design does \emph{not} automatically preserve passivity \cite{gomez2004damping}.

For the constructed $M_d$,
\begin{equation}\label{eq:Reff_blocks}
 R_\mathrm{eff}=\begin{bmatrix}
 \beta a I_3+k_Tbb^\tr & (\beta/2)\calM\\
 (\beta/2)\calM^\tr &K_\tau
 \end{bmatrix}.
\end{equation}
Because $b^\tr\calM=0$, the inverse of the upper-left block acts on the columns of $\calM$ as $(\beta a)^{-1}I_3$. Its Schur complement is
\begin{equation}\label{eq:schur_drag}
 K_\tau-\frac{\beta}{4a}\calM^\tr\calM
 =K_\tau-\frac{\beta k^2}{4a}
 \diag(1,\sec^2\phi,0).
\end{equation}
Consequently, if $K_\tau=\diag(k_\phi,k_\theta,k_\psi)$, the sufficient uniform gain conditions on $|\phi|\le\phi_{\max}<\pi/2$ are
\begin{equation}\label{eq:drag_gains}
 k_\phi>\frac{\overline\beta k^2}{4a},\qquad
 k_\theta>\frac{\overline\beta k^2}{4a\cos^2\phi_{\max}},\qquad
 k_\psi>0.\ 
\end{equation}
The strict inequalities imply $R_\mathrm{eff}(q,\beta)\succeq r_*I_6$ for some $r_*>0$ uniformly on every compact subset of the stated angular domain and for all $\beta\in[\underline\beta,\overline\beta]$.

\begin{theorem}[Nominal drag-assisted stabilization]\label{th:nominal_drag}
Suppose the hypotheses and constructions of Theorem~\ref{th:matching} hold, the drag ratio satisfies \eqref{eq:beta_bounds}, and the angular damping gains obey \eqref{eq:drag_gains} on a neighborhood of $q_d$. Then the physical feedback $T=mw^*$ and \eqref{eq:PFL}, with $\bar\tau=\bar\tau^*$, renders $(q_d,0)$ locally asymptotically stable. No exact knowledge of the viscous-drag coefficient is used by this feedback.
\end{theorem}
\begin{IEEEproof}
Theorem~\ref{th:matching} gives $M_d\succ0$ and an isolated strict nondegenerate local minimum of $V_d$ at $q_d$. Therefore $H_d$ is positive definite about $(q_d,0)$ after subtracting its constant equilibrium value (which is zero under the chosen normalization). By \eqref{eq:Hd_drag}--\eqref{eq:drag_gains}, $\dot H_d\le-r_*\|v\|^2$. A sufficiently small closed sublevel of $H_d$ is compact and contained in the Euler chart and gain-design domain. On the set $\dot H_d=0$ we have $v=0$ and hence $p=0$, $\dot q=0$. Along an invariant trajectory in this set, \eqref{eq:drag_PH} also gives $0=\dot p=-M_d\nabla V_d$, so $\nabla V_d=0$. Positive definiteness of $\nabla^2V_d(q_d)$ makes $q_d$ the only critical point in a sufficiently small neighborhood. LaSalle's invariance principle thus establishes convergence to $(q_d,0)$.
\end{IEEEproof}

\subsection{An explicit local energy sublevel}
Choose constants $\phi_{\max},\theta_{\max}\in(0,\pi/2)$ and $\psi_{\max}\in(0,\pi)$ and define
\begin{align}
 \D_0&=\{q: |\phi|<\phi_{\max},\ |\theta|<\theta_{\max},\
 |\psi-\psi_d|<\psi_{\max}\},\nonumber\\
 h_0&=\min\!\left\{\frac gk(1-\cos\phi_{\max}),
 \frac gk(1-\cos\theta_{\max}),
 \frac{K_\psi\psi_{\max}^2}{2}\right\}.\label{eq:sublevel}
\end{align}
For $0<h<h_0$, the set $\{(q,p):q\in\D_0,\ H_d(q,p)\le h\}$ cannot reach an angular boundary: on $|\phi|=\phi_{\max}$, for instance, $1-b_3\ge1-\cos\phi_{\max}$, and analogously for pitch and yaw. The quadratic term in $\xi-\xi_d$ also bounds the translational coordinates, while $M_d$ is uniformly positive definite on the compact angular closure. Hence the set is compact and forward invariant, provided \eqref{eq:drag_gains} is imposed on $|\phi|\le\phi_{\max}$. On it, $\dot H_d$ is strictly dissipative in $v$, and $V_d$ has no undesired critical point: $\nabla_rV_d=0$ first enforces $\xi=\xi_d$, after which $\nabla_\eta V_d=0$ gives $\phi=\theta=0$, $\psi=\psi_d$ on $\D_0$. Thus every such sublevel belongs to the domain of attraction of the nominal closed loop.

\section{Adaptive Mass and Rotational-Inertia Compensation with Viscous Drag}
\subsection{Unknown parameters and implementable physical feedback}
We now remove the assumption that the exact $m,J$ are known. In this section the physical inertia has the diagonal structure $J=\diag(J_x,J_y,J_z)\succ0$, with all three entries unknown. The symbol $J_2(q,v)$ continues to denote the \emph{skew interconnection matrix} in the IDA-PBC construction, not a physical inertia entry. Introduce the six constant but unknown coefficients
\begin{align}
 \alpha_1&=J_x^{-1},& \kappa_1&=(J_y-J_z)/J_x,\nonumber\\
 \alpha_2&=J_y^{-1},& \kappa_2&=(J_z-J_x)/J_y,\nonumber\\
 \alpha_3&=J_z^{-1},& \kappa_3&=(J_x-J_y)/J_z.\label{eq:alpha_kappa}
\end{align}
Let $\sigma(\omega)=\col(\omega_2\omega_3,\omega_3\omega_1,\omega_1\omega_2)$. The exact Euler equations become
\begin{equation}\label{eq:omega_reg}
 \dot\omega_i=\alpha_i\tau_i+\kappa_i\sigma_i(\omega),
 \qquad i=1,2,3.
\end{equation}
The six estimates need not obey the algebraic identities that link the true physical coefficients: they are control parameters used to cancel a linearly parameterized angular-acceleration mismatch, not asserted to be a physically consistent identified inertia matrix.

Compute $(w^*,\bar\tau^*)$ from \eqref{eq:u_star} using the normalized exact matching solution; this computation involves neither $m$ nor $J$. Define the required body angular acceleration
\begin{equation}\label{eq:nu}
 \nu^*=E^{-1}(\eta)[\bar\tau^*-\dot E(\eta)\omega].
\end{equation}
An implementable physical controller is
\begin{equation}\label{eq:adaptive_input}
 \ T=\hat m\,w^*,\qquad
 \tau_i=\frac{\nu_i^*-\hat\kappa_i\sigma_i(\omega)}{\hat\alpha_i},
 \quad i=1,2,3.\ 
\end{equation}
The estimates are initialized in the physically meaningful region $\hat m>0$, $\hat\alpha_i>0$. For a purely local theorem, sufficiently small initial parameter errors keep them there automatically via the Lyapunov sublevel. Alternatively the usual interval projection may enforce these inequalities globally, with known admissible parameter bounds.

Write $\tilde m=\hat m-m$, $\tilde\alpha_i=\hat\alpha_i-\alpha_i$, and $\tilde\kappa_i=\hat\kappa_i-\kappa_i$. Equations \eqref{eq:omega_reg}--\eqref{eq:adaptive_input} give the \emph{exact}, nonlinearly valid relations
\begin{align}
 \dot\omega_i-\nu_i^*&=-\tilde\alpha_i\tau_i-\tilde\kappa_i\sigma_i,\label{eq:omega_mismatch}\\
 \ddot\eta-\bar\tau^*&=-E(\eta)\delta_\omega,\nonumber\\
 (\delta_\omega)_i&=\tilde\alpha_i\tau_i+\tilde\kappa_i\sigma_i,
 \label{eq:eta_mismatch}\\
 \ddot r-[-ge_3-\beta\dot r+bw^*]
 &=\frac{\tilde m}{m}b\,w^*.\label{eq:mass_mismatch}
\end{align}
In particular, the physical dynamics are \emph{not} exactly feedback-linearized during transients. Instead, the modeling errors appear additively in the acceleration equations and can be canceled in an adaptive Lyapunov derivative.

\subsection{Strict nonlinear Lyapunov estimate: full calculation}
Let $e=q-q_d$ and $v=M_d^{-1}(q)p$. Although the standard IDA-PBC energy $H_d$ will remain the assigned closed-loop Hamiltonian, the scalar augmented function
\begin{equation}\label{eq:W}
 W(q,p)=H_d(q,p)+\epsilon e^\tr v
\end{equation}
will be used \emph{only as an analysis and adaptation function}; the matching equations and the energy-shaping feedback \eqref{eq:u_star} are untouched. The need for this term is not cosmetic. Using $H_d$ alone for direct mass adaptation permits a continuum of incorrect-hover-height equilibria (Remark~\ref{rem:falseeq}). We next derive a strict estimate for \eqref{eq:W} without linearizing the dynamics.

Let $\mathcal K_d(q,p)=\frac12p^\tr M_d^{-1}(q)p$. Because $p=M_dv$, the nominal closed loop \eqref{eq:drag_PH} satisfies
\begin{align}
 \dot v&=-\nabla_qH_d
 +M_d^{-1}\big[(J_2-R-\beta PM_d)v-\dot M_dv\big],\label{eq:vdot}\\
 \dot M_d&=\sum_{j=1}^6
 \frac{\partial M_d}{\partial q_j}(M_dv)_j.\label{eq:Mddot}
\end{align}
Here and throughout, $\nabla_q H_d$ is evaluated at \emph{fixed momentum} $p$, as required by the Hamiltonian equations. Differentiating $S=e^\tr v$ yields exactly
\begin{align}
 \dot S_{\rm nom}={}&v^\tr M_dv-e^\tr\nabla V_d
 -e^\tr M_d^{-1}(R+\beta PM_d)v\nonumber\\
 &+e^\tr\mathcal F_2(q,v),\label{eq:Sdot_exact}\\
 \mathcal F_2(q,v):={}&-\nabla_q\mathcal K_d(q,M_dv)
 +M_d^{-1}(J_2v-\dot M_dv),\label{eq:F2}
\end{align}
where the notation $\nabla_q\mathcal K_d(q,M_dv)$ in \eqref{eq:F2} means the derivative in $q$ \emph{holding $p=M_d(q)v$ fixed at the evaluation point}, not holding $v$ fixed. Equivalently, its $j$th component is $-\frac12v^\tr M_{d,q_j}v$. Thus $\mathcal F_2$ is \emph{exactly quadratic} in $v$, because $J_2$ is linear in $v$ and $\dot M_d$ is linear in $v$.

Choose a sufficiently small convex neighborhood $\mathcal Q$ of $q_d$, with compact closure within the Euler chart, on which the strict inertia and damping conditions hold. By the Hessian estimate in Theorem~\ref{th:matching}, continuity gives constants $\mu>0$, $\mu_V>0$, and $\overline M>0$ such that
\begin{align}
 e^\tr\nabla V_d(q)&\ge\mu\|e\|^2,\qquad
 V_d(q)\ge\frac{\mu_V}{2}\|e\|^2,\nonumber\\
 0\prec M_d(q)&\preceq\overline M I_6,\qquad
 R_\mathrm{eff}(q,\beta)\succeq r_*I_6.\label{eq:bounds_first}
\end{align}
These are nonlinear inequalities, not a local linearization: the first follows by integrating the exact Hessian along the line segment $q_d+s(q-q_d)$, $0\le s\le1$.

For $q\in\mathcal Q$, $\|e\|\le\rho$ and $\beta\in[\underline\beta,\overline\beta]$, define finite constants $C_1,C_2$ satisfying
\begin{align}
 \big\|M_d^{-1}(R+\beta PM_d)\big\|&\le C_1,\label{eq:C1}\\
 \big\|\mathcal F_2(q,v)\big\|&\le C_2\|v\|^2.\label{eq:C2}
\end{align}
The second inequality holds uniformly because $M_d$ and its first derivatives, and the coefficients of $J_2$, are smooth on the compact angular domain. By Young's inequality,
$C_1\|e\|\|v\|\le (\mu/2)\|e\|^2+
(C_1^2/2\mu)\|v\|^2$. Introduce the explicit bound
$C_0:=\overline M+C_2\rho+C_1^2/(2\mu)$.
Combining \eqref{eq:Hd_drag}, \eqref{eq:Sdot_exact}, and \eqref{eq:bounds_first}--\eqref{eq:C2} gives
\begin{align}
 \dot W_{\rm nom}
 &\le-\big[r_*-\epsilon(\overline M+C_2\rho)\big]\|v\|^2
 \nonumber\\
 &\phantom{\le}{}-\epsilon\mu\|e\|^2
 +\epsilon C_1\|e\|\|v\|\nonumber\\
 &\le-\frac{\epsilon\mu}{2}\|e\|^2
 -(r_*-\epsilon C_0)\|v\|^2.
 \label{eq:strictW_full}
\end{align}
Select $\epsilon>0$ sufficiently small that
\begin{equation}\label{eq:eps_conditions}
 \epsilon C_0\le r_*/2,
\end{equation}
and reduce it further, if needed, to make $W$ positive definite. To see the latter explicitly, let $\underline M>0$ be a lower bound for $M_d$ on $\mathcal Q$; then
\begin{equation}\label{eq:Wpositive}
 W\ge\tfrac12\mu_V\|e\|^2
 +\tfrac12\underline M\|v\|^2-\epsilon\|e\|\|v\|,
\end{equation}
which is positive definite for, e.g., $\epsilon<\min\{\mu_V,\underline M\}$. Therefore the \emph{derived}, fully nonlinear estimate is
\begin{equation}\label{eq:strictW}
 \begin{gathered}
 \dot W_{\rm nom}\le-c_q\|q-q_d\|^2-c_v\|v\|^2,\\
 c_q=\tfrac12\epsilon\mu,\qquad c_v=\tfrac12r_*.
 \end{gathered}
\end{equation}
The constants and the neighborhood are determined from the \emph{exact nonlinear matrices}; no Jacobian of the closed-loop vector field or linear Lyapunov equation is introduced.

\subsection{Combined adaptation laws and nonlinear stability theorem}
Define the computable signal
\begin{equation}\label{eq:s_z}
 s:=\nabla_pW=v+\epsilon M_d^{-1}e
 =\col(s_r,s_\eta),\qquad
 z_\omega=E(\eta)^\tr s_\eta.
\end{equation}
The candidate adaptation laws are
\begin{subequations}\label{eq:adapt_laws}
\begin{align}
 \dot{\hat m}&=-\gamma_m w^*b^\tr s_r,\label{eq:adapt_m}\\
 \dot{\hat\alpha}_i&=\gamma_{\alpha_i}(z_\omega)_i\tau_i,\label{eq:adapt_a}\\
 \dot{\hat\kappa}_i&=\gamma_{\kappa_i}(z_\omega)_i\sigma_i(\omega),
 \quad i=1,2,3,\label{eq:adapt_k}
\end{align}
\end{subequations}
where all adaptation gains are strictly positive. Only $q,p,\omega,T,\tau$ and the estimates enter the implementation. In particular no measurement of $\ddot r$ or $\dot\omega$ is required.

\begin{theorem}[Adaptive stabilization under viscous drag]\label{th:adaptive_drag}
Let the desired inertia, interconnection, potential, and normalized control $u^*$ be those in Theorem~\ref{th:matching}. Suppose \eqref{eq:beta_bounds} and the uniform gain condition \eqref{eq:drag_gains} hold, $J=\diag(J_x,J_y,J_z)\succ0$ is constant and unknown, and the kinematic map $E$ remains nonsingular. The physical control \eqref{eq:adaptive_input}, together with \eqref{eq:adapt_laws}, makes the set
\begin{equation}\label{eq:adaptive_equilibria}
 \mathcal E=\{(q,p,\hat m,\hat\alpha,\hat\kappa):
 q=q_d,\ p=0,\ \hat m=m\}
\end{equation}
locally asymptotically attractive in the physical state, for sufficiently small initial configuration, velocity, and parameter-estimation errors with positive $\hat m(0),\hat\alpha_i(0)$. More precisely,
\begin{equation}\label{eq:adaptive_convergence}
 q(t)\to q_d,\qquad \dot q(t)\to0,
 \qquad\hat m(t)\to m,
\end{equation}
while the estimates $\hat\alpha_i,\hat\kappa_i$ remain bounded and need not converge to their true values. No persistent-excitation assumption is imposed. The result is local and concerns constant parameters and the stated ideal actuator model.
\end{theorem}
\begin{IEEEproof}
The actual normalized acceleration is the nominal vector field \eqref{eq:drag_PH} plus
\begin{equation}\label{eq:delta_p}
 \Delta_p=\col\left(\frac{\tilde m}{m}b\,w^*,\ -E\delta_\omega\right).
\end{equation}
Since $W$ depends on the physical acceleration through $\nabla_pW=s$, equations \eqref{eq:mass_mismatch}, \eqref{eq:eta_mismatch}, and \eqref{eq:s_z} yield the exact identity
\begin{align}
 \dot W={}&\dot W_{\rm nom}
 +\frac{\tilde m}{m}w^*b^\tr s_r\nonumber\\
 &-\sum_{i=1}^3(z_\omega)_i
 (\tilde\alpha_i\tau_i+\tilde\kappa_i\sigma_i).\label{eq:W_actual}
\end{align}
Consider the Lyapunov function on the enlarged state space
\begin{equation}\label{eq:L_adapt}
 \mathcal L=W+
 \frac{\tilde m^2}{2\gamma_m m}
 +\sum_{i=1}^{3}\left(
 \frac{\tilde\alpha_i^2}{2\gamma_{\alpha_i}}
 +\frac{\tilde\kappa_i^2}{2\gamma_{\kappa_i}}
 \right).
\end{equation}
All physical parameters are constant, so differentiation and substitution of \eqref{eq:adapt_laws} cancel every cross term in \eqref{eq:W_actual} exactly:
\begin{equation}\label{eq:Ldot_adapt}
 \dot{\mathcal L}=\dot W_{\rm nom}
 \le-c_q\|e\|^2-c_v\|v\|^2.
\end{equation}
For sufficiently small $\mathcal L(0)$ the closed sublevel lies entirely in the neighborhood used for \eqref{eq:strictW}, and the estimates $\hat m,\hat\alpha_i$ remain positive and bounded away from zero. Standard local existence and the decrease of $\mathcal L$ therefore give forward completeness within this compact sublevel and boundedness of all physical and estimator variables. In particular $\dot{\mathcal L}=0$ only when $e=0$ and $v=0$. On that set, $\omega=0$, $\sigma=0$, $w^*(q_d,0)=g$, and $\bar\tau^*(q_d,0)=0$. The adaptation laws are then stationary, but the physical translational dynamics give
\begin{equation}\label{eq:inv_hover}
 \ddot r=\left(\frac{\hat m}{m}-1\right)g e_3.
\end{equation}
Since $g>0$, an invariant solution with $e=v=0$ must have $\hat m=m$. Conversely, at $\hat m=m$ and $e=v=0$, the physical torque command is zero regardless of $\hat\alpha,\hat\kappa$, and the vehicle remains at hover. Thus the largest invariant subset of $\{\dot{\mathcal L}=0\}$ is exactly \eqref{eq:adaptive_equilibria} intersected with the selected local sublevel. LaSalle's principle implies convergence of the physical state and the mass estimate as asserted. The rotational estimates are not required to be identifiable at hover, where both $\nu^*$ and $\sigma$ vanish.
\end{IEEEproof}

\begin{remark}[Positive estimates and projection]\label{rem:projection}
The theorem is deliberately local: by restricting $\mathcal L(0)$, positivity of the inverse-inertia and mass estimates follows from their initial closeness to the strictly positive true parameters. In implementation, projections onto compact intervals $[m_-,m_+]\subset(0,\infty)$ and $[\alpha_{i,-},\alpha_{i,+}]\subset(0,\infty)$, together with bounded intervals for $\hat\kappa_i$, can prevent parameter drift and singular divisions. If each true parameter lies in the respective interval, the standard projection inequality makes the contribution of the projected update no larger than that of the unconstrained update in \eqref{eq:Ldot_adapt}. Near a strictly interior true parameter, a sufficiently small initial sublevel does not activate projection at all, so the preceding smooth LaSalle proof applies verbatim.
\end{remark}

\begin{remark}[Why direct energy adaptation alone is insufficient]\label{rem:falseeq}
If one omits $\epsilon e^\tr v$ and uses the update $\dot{\hat m}=-\gamma_m w^*b^\tr v_r$, the augmented derivative is nonpositive but a height-offset equilibrium remains. For $r=r_d+\delta e_3$, $\eta=\col(0,0,\psi_d)$, and $p=0$, the normalized nominal thrust command satisfies $w^*=g-aK_z\delta$. If $\hat m(g-aK_z\delta)=mg$, then $\ddot r=0$, angular acceleration is zero, the drag force vanishes, and all passivity-output-based parameter updates stop. Thus, for any sufficiently small $\delta$ with $g-aK_z\delta>0$,
\begin{equation}\label{eq:false_hover}
 \hat m=\frac{mg}{g-aK_z\delta},\qquad z=z_d+\delta
\end{equation}
is an unintended equilibrium. Therefore the strictification in \eqref{eq:W} is necessary for the particular direct adaptive design \eqref{eq:adaptive_input}--\eqref{eq:adapt_laws}; the positivity of physical drag alone cannot eliminate these stationary offsets.
\end{remark}

\begin{remark}[Scope of the dynamic-parameter claim]
The adaptive law does not require the exact mass, the three diagonal inertias, or the translational-drag coefficient. The theoretical model still requires known kinematics, gravity, thrust direction, and the \emph{structure} of the diagonal-inertia equations. Its uncertainty claim does not include arbitrary off-diagonal inertia, unknown actuator gains, rotor dynamics, unmodeled torques, or changing payload mass. The six independently adapted coefficients in \eqref{eq:alpha_kappa} constitute an overparameterization of the three physical moments; boundedness rather than physical consistency of their estimates is sufficient for the stated regulation theorem.
\end{remark}

\section{Drag-Free Model: Nominal and Fully Adaptive Regulation}
\subsection{Nominal drag-free local asymptotic stability}
Set $f_v=0$ (hence $\beta=0$) and assume $m,J$ are known for this subsection. The exact matching solution, normalized feedback, and port-Hamiltonian form remain \eqref{eq:Hd}--\eqref{eq:ideal_PH}. Now the dissipation is only semidefinite:
\begin{equation}\label{eq:dragfree_diss}
 \dot H_d=-k_T(b^\tr v_r)^2-v_\eta^\tr K_\tau v_\eta\le0.
\end{equation}
Because $G$ has only four columns, $\dot H_d=0$ does not imply $v=0$. The following recovers the nonlinear zero-output invariance analysis of the original manuscript without using a linearized model.

\begin{proposition}[Nominal drag-free stabilization]\label{prop:dragfree}
For the exact matching solution of Theorem~\ref{th:matching}, the equilibrium $(q_d,0)$ of the drag-free nominal model \eqref{eq:ideal_PH} is asymptotically stable. More precisely, let
\begin{align}
 \D&=\{q:|\phi|,|\theta|<\pi/2,\nonumber\\
 &\hspace{25mm}|\psi-\psi_d|<\pi\},\nonumber\\
 h_*&=\min\{g/k,K_\psi\pi^2/2\}.
 \label{eq:D_full}
\end{align}
For every $h<h_*$, the compact energy sublevel $\{(q,p):q\in\D,\ H_d(q,p)\le h\}$ is forward invariant and all of its trajectories converge to $(q_d,0)$.
\end{proposition}
\begin{IEEEproof}
On the largest invariant set in $\{\dot H_d=0\}$, equation \eqref{eq:dragfree_diss} gives $v_\eta=0$ and $b^\tr v_r=0$. The port-Hamiltonian configuration equation then gives
\begin{equation}\label{eq:zero_kin}
 \dot r=a v_r,\qquad \dot\eta=\calM^\tr v_r,
 \qquad \dot b=-kv_r,\qquad \dot\xi=0,
\end{equation}
where the identity $b_\phi b_\phi^\tr+\sec^2\!\phi\,b_\theta b_\theta^\tr=I_3-bb^\tr$ was used to compute $\dot b$. The relation $J_2v=\dot M_dv$ holds on this zero-output set; indeed, the translational components of both are zero, while their angular components equal $\mathcal J^\tr\calM^\tr v_r$ (notation defined in Theorem~\ref{th:matching}). Differentiating $p=M_dv$ along a trajectory entirely in that set, equation \eqref{eq:ideal_PH} therefore gives
\begin{equation}\label{eq:zero_vdot}
 \dot v=-\nabla_q V_d.
\end{equation}
In particular,
\begin{equation}\label{eq:zero_rel}
 \dot\xi=0,\qquad \dot b=-kv_r,\qquad
 \dot v_r=-K(\xi-\xi_d).
\end{equation}
Because $\xi$ is constant on the zero-output trajectory, $v_r$ is affine and $b$ is a quadratic polynomial in time. Yet $\|b(t)\|=1$ for every time on a complete invariant trajectory. A bounded polynomial on an unbounded interval is constant; hence $v_r=0$ and $\xi=\xi_d$. Thus $v=0$ and $p=0$, and invariance of \eqref{eq:ideal_PH} requires $\nabla V_d(q)=0$. In the stated Euler domain, the only such point is $q_d$, as shown after \eqref{eq:sublevel}. Therefore the largest invariant set is the desired equilibrium.

For $h<h_*$ the potential contribution $g(1-b_3)/k$ prevents approach to $|\phi|=\pi/2$ or $|\theta|=\pi/2$, and the yaw quadratic prevents approach to $|\psi-\psi_d|=\pi$. The $\xi$ quadratic bounds $r$, while $M_d$ and its inverse are uniformly bounded on the resulting compact angular subset. Hence the sublevel is compact and forward invariant. LaSalle's theorem proves convergence.
\end{IEEEproof}

\subsection{Simultaneous mass and inertia uncertainty without viscous drag}
We now develop an adaptive controller for the \emph{same drag-free four-input model} without assuming that either $m$ or the diagonal body inertia $J$ is known.  Unlike the drag-assisted development of Section~V, the argument below uses the \emph{unmodified shaped Hamiltonian} $H_d$, not the strictification $W$.  The essential extra mechanism is a filtered prediction error that enforces recovery of the nominal acceleration dynamics on the largest invariant zero-dissipation set.  This section therefore does not invoke viscous damping, a linearization of the plant, an acceleration measurement, or an externally imposed persistent-excitation condition.

\subsubsection{Exact uncertain dynamics and physical input realization}
Let $f_v=0$, let $m>0$ be constant and unknown, and suppose $J=\diag(J_x,J_y,J_z)\succ0$ is constant with unknown diagonal entries.  We use the physical inertial-coordinate position $r$, body angular velocity $\omega$, and the exact Euler kinematics \eqref{eq:physical_kin}.  Introduce the constant reciprocal-inertia and gyroscopic coefficients $\alpha_i,\kappa_i$ given in \eqref{eq:alpha_kappa}.  The three scalar rotational equations \eqref{eq:omega_reg} remain valid, with the corresponding known signals $\sigma_i(\omega)$.

Compute the normalized nominal IDA-PBC command $u^*=\col(w^*,\bar\tau^*)$ from \eqref{eq:u_star}, using the exact matching solution of Theorem~\ref{th:matching}; this computation does not require the physical mass or body inertia.  Define $\nu^*$ by \eqref{eq:nu}.  The physical thrust and body torques are applied as
\begin{equation}\label{eq:df_physical_control}
 \ T=\hat m\,w^*,\qquad
 \tau_i=\frac{\nu_i^*-\hat\kappa_i\sigma_i(\omega)}{\hat\alpha_i},
 \quad i=1,2,3.\ 
\end{equation}
Here $\hat m,\hat\alpha_i,\hat\kappa_i$ are adaptive variables; their updates are specified below.  Let $\tilde m=\hat m-m$, $\tilde\alpha_i=\hat\alpha_i-\alpha_i$, and $\tilde\kappa_i=\hat\kappa_i-\kappa_i$.  Direct substitution into the \emph{physical}, nonlinear equations yields the exact identities
\begin{subequations}\label{eq:df_exact_residuals}
\begin{align}
 \ddot r&=-ge_3+bw^*+\frac{\tilde m}{m}bw^*,\label{eq:df_residual_r}\\
 \dot\omega_i&=\nu_i^*-(\tilde\alpha_i\tau_i+\tilde\kappa_i\sigma_i),\label{eq:df_residual_omega}\\
 \ddot\eta&=\bar\tau^*-E(\eta)\delta_\omega,\qquad
 (\delta_\omega)_i=\tilde\alpha_i\tau_i+\tilde\kappa_i\sigma_i.
 \label{eq:df_residual_eta}
\end{align}
\end{subequations}
No approximation has been made: in particular, \eqref{eq:df_residual_eta} accounts for the complete gyroscopic terms and the Euler-rate transformation.  As in the drag-assisted case, the uncertain quantities enter only in the \emph{physical realization} of the four normalized commands, not in the two matching PDEs.

Define the IDA-PBC passivity outputs
\begin{align}
 v&=\col(v_r,v_\eta)=M_d^{-1}p,\nonumber\\
 y_T&:=b^\tr v_r,\quad y_\eta:=v_\eta,\quad
 \zeta:=E(\eta)^\tr v_\eta.
 \label{eq:df_outputs}
\end{align}
Because $\nabla_pH_d=v$, the exact energy identity along the \emph{uncertain} drag-free physical closed loop is
\begin{align}
 \dot H_d={}&-k_Ty_T^2-y_\eta^\tr K_\tau y_\eta
 +\frac{\tilde m}{m}w^*y_T\nonumber\\
 &{}-\sum_{i=1}^{3}\zeta_i
  (\tilde\alpha_i\tau_i+\tilde\kappa_i\sigma_i).
 \label{eq:df_actual_energy}
\end{align}
This identity follows directly by subtracting the nominal port-Hamiltonian acceleration \eqref{eq:ideal_PH} from \eqref{eq:df_exact_residuals} and contracting the resulting acceleration mismatch with $v$.  It uses neither the angular feedback-linearization approximation nor a locally linearized dynamics model.

\subsubsection{Exact filtered regressions without acceleration sensors}
Fix an arbitrary filter constant $\lambda>0$ and denote by
\begin{equation}\label{eq:df_filter_definition}
 \mathcal F_\lambda[h](t)
 :=\int_0^t e^{-\lambda(t-s)}h(s)\,ds
\end{equation}
the zero-initial-condition stable first-order filter.  Equivalently, if $z_h=\mathcal F_\lambda[h]$ then $\dot z_h=-\lambda z_h+h$, $z_h(0)=0$.  The following identities \emph{exactly} relate measured signals and fixed unknown physical parameters.

For the translational equation $m(\ddot r+ge_3)=Tb$, define the vector filters
\begin{align}
 \dot x_r&=-\lambda x_r+\dot r,\nonumber\\
 \dot Z_m&=-\lambda Z_m+Tb,\nonumber\\
 x_r(0)&=Z_m(0)=0.
 \label{eq:df_mass_filters}
\end{align}
and the directly computable vector
\begin{equation}\label{eq:df_mass_Y}
 Y_m:=\dot r-e^{-\lambda t}\dot r(0)
        -\lambda x_r+
        \frac{g}{\lambda}(1-e^{-\lambda t})e_3.
\end{equation}
Convolution of $\ddot r+ge_3$ and integration by parts show that
\begin{equation}\label{eq:df_mass_regression}
 \ Z_m=mY_m,\qquad
 \varepsilon_m:=Z_m-\hat mY_m=-\tilde mY_m.\ 
\end{equation}
Notice that $Y_m$ is calculated from $\dot r$, its filtered value, known gravity, time, and the stored initial velocity; it does not contain $\ddot r$ or $m$.

For the $i$th rotational equation \eqref{eq:omega_reg}, use the three scalar filters
\begin{align}
 \dot x_{\omega i}&=-\lambda x_{\omega i}+\omega_i,\nonumber\\
 \dot U_i&=-\lambda U_i+\tau_i,\qquad
 \dot S_i=-\lambda S_i+\sigma_i(\omega),
 \label{eq:df_rot_filters}
\end{align}
initialized at zero, and set
\begin{equation}\label{eq:df_rot_Y}
 Y_i:=\omega_i-e^{-\lambda t}\omega_i(0)-\lambda x_{\omega i}.
\end{equation}
By filtering $\dot\omega_i=\alpha_i\tau_i+\kappa_i\sigma_i$ and integrating by parts, we obtain the \emph{exact} scalar regressions
\begin{align}
 Y_i&=\alpha_iU_i+\kappa_iS_i,\nonumber\\
 \varepsilon_i&:=Y_i-\hat\alpha_iU_i-\hat\kappa_iS_i\nonumber\\
 &=-\tilde\alpha_iU_i-\tilde\kappa_iS_i.
 \label{eq:df_rot_regression}
\end{align}
The body rate $\omega$ is either directly measured or computed from nonsingular Euler kinematics as $\omega=E^{-1}(\eta)\dot\eta$.  No linear or angular acceleration measurement or numerical differentiation is required.  The use of the \emph{applied} signals $T$ and $\tau_i$, rather than the virtual nominal commands, is essential for the identities \eqref{eq:df_mass_regression} and \eqref{eq:df_rot_regression}.

\subsubsection{Composite adaptive laws and exact energy cancellation}
Select $\gamma_m,\rho_m,\rho_J,\gamma_{\alpha_i},\gamma_{\kappa_i}>0$ and update the unknown parameter estimates according to
\begin{subequations}\label{eq:df_composite_laws}
\begin{align}
 \dot{\hat m}
   &=-\gamma_m w^*y_T
     +\gamma_m\rho_mY_m^\tr\varepsilon_m,
     \label{eq:df_comp_mass}\\
 \dot{\hat\alpha}_i
   &=\gamma_{\alpha_i}
     \big(\zeta_i\tau_i+\rho_JU_i\varepsilon_i\big),
     \label{eq:df_comp_alpha}\\
 \dot{\hat\kappa}_i
   &=\gamma_{\kappa_i}
     \big(\zeta_i\sigma_i+\rho_JS_i\varepsilon_i\big),
     \quad i=1,2,3.
     \label{eq:df_comp_kappa}
\end{align}
\end{subequations}
The first term in each equation is the IDA-PBC passivity compensation derived from \eqref{eq:df_actual_energy}; the second is a prediction-error correction based on the exact filters.  The scalar $\rho_m$ and $\rho_J$ are weighting gains, not assumptions on trajectory excitation.

For fixed but unknown true parameters, consider the \emph{unmodified} desired Hamiltonian together with quadratic estimation errors:
\begin{equation}\label{eq:df_composite_L}
 \ \mathcal L_{\rm df}=H_d+
 \frac{\tilde m^2}{2\gamma_m m}
 +\sum_{i=1}^3\left(
 \frac{\tilde\alpha_i^2}{2\gamma_{\alpha_i}}
 +\frac{\tilde\kappa_i^2}{2\gamma_{\kappa_i}}
 \right).\ 
\end{equation}
The true $m$ in the \emph{analysis function} is not needed by the controller.  Differentiating \eqref{eq:df_composite_L} and using \eqref{eq:df_actual_energy} gives, before cancellation,
\begin{align}
 \dot{\mathcal L}_{\rm df}={}&-k_Ty_T^2-y_\eta^\tr K_\tau y_\eta
 +\frac{\tilde m}{m}w^*y_T\nonumber\\
 &-\sum_i\zeta_i(\tilde\alpha_i\tau_i+\tilde\kappa_i\sigma_i)
 +\frac{\tilde m}{\gamma_m m}\dot{\hat m}\nonumber\\
 &+\sum_i\left(
  \frac{\tilde\alpha_i}{\gamma_{\alpha_i}}\dot{\hat\alpha}_i
 +\frac{\tilde\kappa_i}{\gamma_{\kappa_i}}\dot{\hat\kappa}_i
 \right).
 \label{eq:df_L_before}
\end{align}
Substituting \eqref{eq:df_composite_laws} eliminates the mixed passivity terms.  Furthermore, the exact regression errors imply
\begin{align}
 \tilde mY_m^\tr\varepsilon_m&=-\|\varepsilon_m\|^2,\nonumber\\
 (\tilde\alpha_iU_i+\tilde\kappa_iS_i)\varepsilon_i
 &=-\varepsilon_i^2.
\end{align}
Consequently, without linearization or estimation of physical damping,
\begin{equation}\label{eq:df_Ldot}
 \ \dot{\mathcal L}_{\rm df}
  =-k_Ty_T^2-y_\eta^\tr K_\tau y_\eta
  -\frac{\rho_m}{m}\|\varepsilon_m\|^2
  -\rho_J\sum_{i=1}^3\varepsilon_i^2\le0.\ 
\end{equation}
The derivative in \eqref{eq:df_Ldot} is in general only \emph{negative semidefinite}: the result below does \emph{not} infer convergence of all states directly from that inequality.  Instead, the filtered prediction-error conditions supply the missing step in the nonlinear LaSalle invariance argument.

\begin{theorem}[Drag-free adaptive regulation with unknown mass and inertia]
\label{th:dragfree_composite}
Consider \eqref{eq:physical} with $f_v=0$, constant unknown $m>0$, and constant unknown \emph{diagonal} $J=\diag(J_x,J_y,J_z)\succ0$, with the known rigid-body kinematic and input structures specified in Section~II.  Let the normalized IDA-PBC objects $(M_d,J_2,V_d,u^*)$ be given by Theorem~\ref{th:matching}, with $K_v\succ0$.  Apply \eqref{eq:df_physical_control} and the zero-initialized filters \eqref{eq:df_mass_filters}, \eqref{eq:df_rot_filters}, together with the composite update \eqref{eq:df_composite_laws}.  For sufficiently small initial errors in configuration, velocity, mass, and the six rotational estimates, with $\hat m(0)>0$ and $\hat\alpha_i(0)>0$, the closed-loop solution exists for all $t\ge0$ in a neighborhood of hover and satisfies
\begin{equation}\label{eq:df_convergence}
 \ q(t)\to q_d,\qquad \dot q(t)\to0,
 \qquad\hat m(t)\to m.\ 
\end{equation}
All rotational estimates remain bounded; convergence of $\hat\alpha_i$ and $\hat\kappa_i$ to their respective physical values is \emph{not required}.  No independent persistent-excitation hypothesis is imposed.  The result is a \emph{local} regulation assertion for the stated ideal, constant-parameter drag-free model.
\end{theorem}
\begin{IEEEproof}
\emph{(i) Local boundedness, estimate positivity, and forward completeness.}
Theorem~\ref{th:matching} establishes $M_d\succ0$ and a nondegenerate strict local minimum of $V_d$ at $q_d$.  Thus $H_d(q,p)$ is positive definite in $(q-q_d,p)$ on a sufficiently small chart neighborhood.  Because the true mass and reciprocal inertias are positive constants, the parameter-error terms in \eqref{eq:df_composite_L} are also positive definite in the estimation errors.  Choose a sufficiently small closed sublevel $\{\mathcal L_{\rm df}\le h\}$ about $(q_d,0,m,\alpha,\kappa)$, contained in the matching domain and the region where $w^*(q,p)>0$, $\hat m>0$, and $\hat\alpha_i>0$.  In particular, one may impose $w^*\ge w_{\min}>0$, $\hat m\ge m_->0$, and $\hat\alpha_i\ge a_{i,-}>0$ on this sublevel.  By \eqref{eq:df_Ldot}, the sublevel is forward invariant in the physical and estimator variables.  Compactness, smoothness of the Euler map, and boundedness of the applied inputs on it exclude finite escape time.  The stable filters \eqref{eq:df_mass_filters} and \eqref{eq:df_rot_filters}, initialized at zero and driven by bounded physical signals, are themselves bounded; the stored initial velocities and the exponential $e^{-\lambda t}$ are also bounded.  Thus the full physical--estimator--filter trajectory is precompact.

\emph{(ii) Characterization of the zero-derivative invariant set.}
For any complete trajectory contained in the largest invariant subset of $\{\dot{\mathcal L}_{\rm df}=0\}$, the exact identity \eqref{eq:df_Ldot} implies, \emph{identically in time},
\begin{equation}\label{eq:df_zero_conditions}
 y_T=0,\qquad v_\eta=0,\qquad
 \varepsilon_m=0,\qquad
 \varepsilon_i=0\quad (i=1,2,3).
\end{equation}
In particular, $\zeta=E^\tr v_\eta=0$.  Substitution into the adaptive laws \eqref{eq:df_composite_laws} gives $\dot{\hat m}=\dot{\hat\alpha}_i=\dot{\hat\kappa}_i=0$ \emph{on the invariant trajectory}.  These vanishing parameter derivatives are crucial and cannot be inferred merely from $y_T=v_\eta=0$ without the composite prediction-error conditions.

\emph{(iii) Exact recovery of the mass-dependent translational acceleration.}
From the filter definitions, the following differential identities hold for every trajectory:
\begin{align}
 \dot Y_m&=-\lambda Y_m+\ddot r+ge_3,\nonumber\\
 \dot Z_m&=-\lambda Z_m+Tb.
\end{align}
Therefore the prediction error obeys the \emph{exact} differential equation
\begin{align}
 \dot\varepsilon_m={}&-\lambda\varepsilon_m+Tb
  -\hat m(\ddot r+ge_3)
  -\dot{\hat m}Y_m.
 \label{eq:df_epsm_dot}
\end{align}
On the invariant trajectory, $\varepsilon_m=\dot\varepsilon_m=\dot{\hat m}=0$, so $Tb=\hat m(\ddot r+ge_3)$.  The physical drag-free dynamics simultaneously give $Tb=m(\ddot r+ge_3)$.  Subtraction yields
\begin{equation}\label{eq:df_mass_invariant}
 \tilde m(\ddot r+ge_3)=0.
\end{equation}
But $\ddot r+ge_3=(T/m)b$, $b^\tr b=1$, and $T=\hat m w^*>0$ in the selected neighborhood.  Thus $\ddot r+ge_3\ne0$ and \eqref{eq:df_mass_invariant} forces $\tilde m=0$.  Hence $\hat m=m$ on every such invariant trajectory, and \eqref{eq:df_residual_r} reduces \emph{exactly} to the nominal translational equation.

\emph{(iv) Exact recovery of the nominal angular acceleration, without identifying all inertia parameters.}
Differentiating \eqref{eq:df_rot_Y} using the three filter equations gives
\begin{equation}\label{eq:df_Yrot_dot}
 \dot Y_i=-\lambda Y_i+\dot\omega_i,
 \quad \dot U_i=-\lambda U_i+\tau_i,
 \quad \dot S_i=-\lambda S_i+\sigma_i.
\end{equation}
Consequently,
\begin{align}
 \dot\varepsilon_i={}&-\lambda\varepsilon_i
 +\dot\omega_i-\hat\alpha_i\tau_i
 -\hat\kappa_i\sigma_i\nonumber\\
 &-\dot{\hat\alpha}_iU_i-\dot{\hat\kappa}_iS_i.
 \label{eq:df_epsi_dot}
\end{align}
On the invariant trajectory, $\varepsilon_i=\dot\varepsilon_i=\dot{\hat\alpha}_i=\dot{\hat\kappa}_i=0$, and therefore
\begin{equation}\label{eq:df_restore_nu}
 \dot\omega_i=\hat\alpha_i\tau_i+\hat\kappa_i\sigma_i
   =\nu_i^*,\qquad i=1,2,3,
\end{equation}
where the second equality follows from the actual physical torque command \eqref{eq:df_physical_control}.  The Euler-kinematic identity $\ddot\eta=\dot E\omega+E\dot\omega$ then gives
\begin{equation}\label{eq:df_restore_eta}
 \ddot\eta=\dot E\omega+E\nu^*=\bar\tau^*.
\end{equation}
This argument establishes \emph{zero rotational acceleration mismatch on the invariant set}; it nowhere assumes or concludes that the individual inertia estimates are correct.

\emph{(v) Nonlinear detectability and convergence.}
By parts (iii)--(iv), the complete physical state on any invariant trajectory satisfying \eqref{eq:df_zero_conditions} evolves \emph{exactly} according to the original, nominal, \emph{drag-free} port-Hamiltonian dynamics \eqref{eq:ideal_PH}.  Its passivity outputs obey $b^\tr v_r=0$ and $v_\eta=0$ for all time.  The proof of Proposition~\ref{prop:dragfree} therefore applies without alteration: $\dot\xi=0$, $\dot b=-kv_r$, and $\dot v_r=-K(\xi-\xi_d)$.  Boundedness of $\|b(t)\|=1$ forces $v_r=0$, then $\xi=\xi_d$, and finally $\nabla V_d(q)=0$.  Within the selected neighborhood, the only such critical point is $q_d$, and $p=0$.  Thus the physical part of the largest invariant subset of $\{\dot{\mathcal L}_{\rm df}=0\}$ is exactly $(q_d,0)$ and its mass-estimate part is $\hat m=m$.  The rotational parameters may take other bounded values compatible with the vanishing filtered errors.

For formal application of LaSalle, augment the state with all stable filter variables, the constant stored initial velocities, and $s=e^{-\lambda t}$ satisfying $\dot s=-\lambda s$; on the invariant initialization manifold $s(0)=1$ and the filters begin at zero.  The augmented dynamics are autonomous, and the trajectory is precompact as proved in part (i).  The standard invariance principle applied to \eqref{eq:df_Ldot} now implies approach to its largest invariant subset.  Its physical and mass-estimate components have just been shown to equal $(q_d,0,m)$, proving \eqref{eq:df_convergence}.  No linearized model, artificial viscous damping, or assumed parameter identification was used.
\end{IEEEproof}

\begin{remark}[Why the composite terms matter]
If the prediction-error terms are removed from \eqref{eq:df_composite_laws}, the derivative of the augmented energy is still nonpositive, but the invariance argument cannot force exact recovery of the uncertain accelerations.  For example, with $r=r_d+\delta e_3$, $\eta=\col(0,0,\psi_d)$, and $p=0$, the pure passivity-based mass law stops even when $\delta\ne0$; choosing $\hat m=mg/(g-aK_z\delta)$ makes that incorrect-height configuration stationary.  The composite mass prediction error does \emph{not} vanish there for $\hat m\ne m$, since the actual steady-state relation is $Z_m=mY_m$ and the hover thrust is nonzero.  Likewise, the rotational prediction errors force the \emph{actual} angular acceleration to equal $\nu^*$ on any zero-dissipation invariant trajectory even though individual inertial coefficients may remain unidentified.  Thus the filtered regressions close a concrete nonlinear detectability gap, rather than merely adding damping to the parameter estimates.
\end{remark}

\begin{remark}[No externally imposed persistent excitation]
The proof requires neither a lower bound of the customary form $\int_t^{t+T}\Phi(s)^\tr\Phi(s)\,ds\succeq\mu I$ nor convergence of all parameter estimates.  It does use the physical fact that $w^*(q_d,0)=g>0$ and hence that $T>0$ locally.  This nonzero trim thrust provides information for the \emph{single} mass parameter: at exact hover, $Y_m(t)\to(g/\lambda)e_3$, so the mass regression is not asymptotically zero.  By contrast, the torque and gyroscopic regressors $U_i,S_i$ vanish at hover, and no identification of the rotational parameters is asserted.  This distinction should be preserved when interpreting ``without persistent excitation.''
\end{remark}

\begin{remark}[Implementability and precise uncertainty scope]
The drag-free composite control uses $q,\dot q,\omega$, the actually commanded thrust/torque, and states of stable first-order filters.  It does not need $m$, $J_x,J_y,J_z$, $\ddot r$, $\dot\omega$, or the actual numerical values of the six inertial coefficients $\alpha_i,\kappa_i$.  It assumes the \emph{diagonal structure} of $J$, exact rigid-body kinematics, known gravity and thrust direction, constant parameters, and ideal realization of the four input channels.  Small initial parameter errors guarantee that $\hat m$ and $\hat\alpha_i$ remain strictly positive in the local Lyapunov sublevel.  If global positivity safeguards are desired, interval projections with physically admissible parameter bounds can be used, but their effect on the composite derivative and invariant-set proof must be checked explicitly rather than assumed.  The local theorem requires no projection.
\end{remark}

\section{Numerical Simulations With Literature-Based Physical Parameters}
\subsection{Physical model, gains, and initial conditions}
To assess the full nonlinear controller on an experimentally characterized vehicle, we adopt the mass and diagonal inertia identified for an AscTec Hummingbird quadrotor in \cite{dong2015testbed}:
\begin{equation}\label{eq:sim_physical}
\begin{aligned}
 m&=0.547\ \mathrm{kg},\\
 (J_x,J_y,J_z)&=(3.3,3.3,5.8)\times10^{-3}\ \mathrm{kg\,m^2}.
\end{aligned}
\end{equation}
The same platform's viscous translation coefficient was not reported in that reference. We therefore use $f_v=0.153\ \mathrm{N\,s/m}$ as a \emph{representative modeling value}, motivated by the separately measured linear-drag coefficient of a comparably sized, $0.554$-kg quadrotor in \cite{hattenberger2023drag}. This does not constitute a drag measurement on the Hummingbird. The resulting ratio is $\beta=f_v/m\approx0.2797\ \mathrm{s^{-1}}$. The constant isotropic inertial-frame viscous-drag law and ideal thrust/torque actuation remain the assumptions of \eqref{eq:physical}. No rotor lag or input saturation is imposed in these model-level numerical tests.

The controller uses $g=9.81\ \mathrm{m/s^2}$ and
\begin{equation}\label{eq:sim_gains}
\begin{aligned}
&a=d=1,\quad k=0.8,\quad K=2I_3,\quad K_\psi=1,\\
&k_T=1.5,\qquad K_\tau=1.5I_3.
\end{aligned}
\end{equation}
These gains satisfy \eqref{eq:drag_gains} for the adopted $\beta$ throughout the small-angle simulated operating region. Both scenarios start at the identical configuration
\begin{equation}\label{eq:sim_init}
\begin{aligned}
q_d&=[0,0,1,0,0,0]^\tr,\\
q(0)&=[0.28,-0.23,1.20,0.065,-0.070,0.055]^\tr,\\
\dot q(0)&=0.
\end{aligned}
\end{equation}
Position coordinates are in meters and Euler angles in radians. All differential equations are integrated in physical coordinates using an adaptive-step DOP853 Runge--Kutta solver over $20$~s with relative/absolute tolerances $2\times10^{-9}$ and $2\times10^{-11}$, respectively. Neither simulation uses a linearized plant, identified lumped closed-loop response, or prescribed synthetic decay curves.

\subsection{Known-parameter IDA-PBC}
\begin{figure*}[!t]
\centering
\begin{minipage}[t]{0.49\textwidth}
\centering
\includegraphics[width=\linewidth]{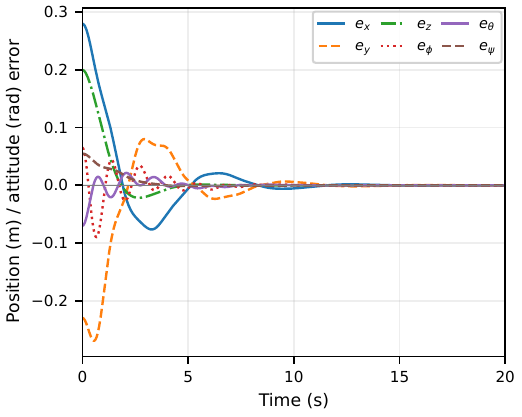}
\par\footnotesize (a) Six configuration errors.
\end{minipage}\hfill
\begin{minipage}[t]{0.49\textwidth}
\centering
\includegraphics[width=\linewidth]{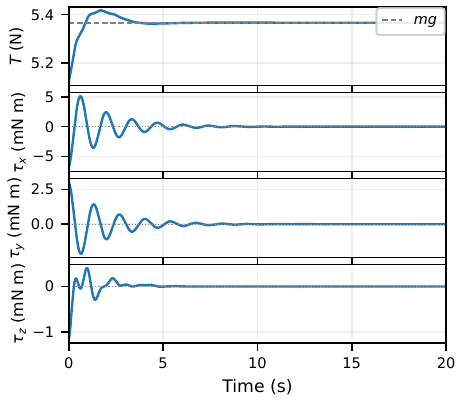}
\par\footnotesize (b) Thrust and three body torques.
\end{minipage}
\caption{Nominal, known-parameter IDA-PBC with translational viscous drag. The numerical model uses the mass and inertia in \eqref{eq:sim_physical} and the representative drag coefficient stated in the text.}
\label{fig:sim_nominal}
\end{figure*}

The known-parameter experiment uses $T=mw^*$ and the exact gyroscopic/kinematic compensation \eqref{eq:PFL} with $\bar\tau=\bar\tau^*$, while the actual translational viscous drag acts on the plant and is not explicitly canceled. Fig.~\ref{fig:sim_nominal}(a) presents the three position errors and three Euler-angle errors. Fig.~\ref{fig:sim_nominal}(b) reports the physical thrust and three body torque commands, as four vertically stacked narrow time histories with thrust in newtons and torque components in millinewton-meters. At $t=20$~s, $\|q-q_d\|_2=1.39\times10^{-4}$ and $\|\dot q\|_2=1.33\times10^{-4}$. The thrust tends to $mg\approx5.366\ \mathrm N$, and the body torques tend to zero.

\subsection{Simultaneously unknown mass and rotational inertia}
The adaptive experiment uses the same physical plant and initial condition, but implements \eqref{eq:adaptive_input} and the \emph{direct} adaptation laws \eqref{eq:adapt_laws} based on $W$ in \eqref{eq:W}. The physical mass, inertia and drag coefficients are not supplied to the feedback or update equations. The initial parameter estimates are
\begin{equation}\label{eq:sim_initial_estimates}
\begin{aligned}
\hat m(0)&=0.76m=0.41572\ \mathrm{kg},\\
\hat\alpha(0)&=\operatorname{diag}(0.75,1.25,0.80)\,\alpha,\\
\hat\kappa(0)&=0_{3\times1},
\end{aligned}
\end{equation}
where $\alpha=(J_x^{-1},J_y^{-1},J_z^{-1})^\tr$ and $\kappa$ are the true coefficients as defined in \eqref{eq:alpha_kappa}; they appear in \eqref{eq:sim_initial_estimates} \emph{only to specify the simulated initial mismatch}, and are not passed to the adaptive algorithm. The numerical adaptation gains are
\begin{equation}\label{eq:sim_adaptation_gains}
\begin{aligned}
\epsilon&=0.22,\qquad\gamma_m=0.06,\\
(\gamma_{\alpha_1},\gamma_{\alpha_2},\gamma_{\alpha_3})&=(7,7,2.2)\times10^4,\\
\gamma_{\kappa_i}&=0.5,\qquad i=1,2,3.
\end{aligned}
\end{equation}
All estimates remain in the positive-mass/positive-reciprocal-inertia domain, so no projection is activated or needed in the numerical integration.

\begin{figure*}[!t]
\centering
\begin{minipage}[t]{0.49\textwidth}
\centering
\includegraphics[width=\linewidth]{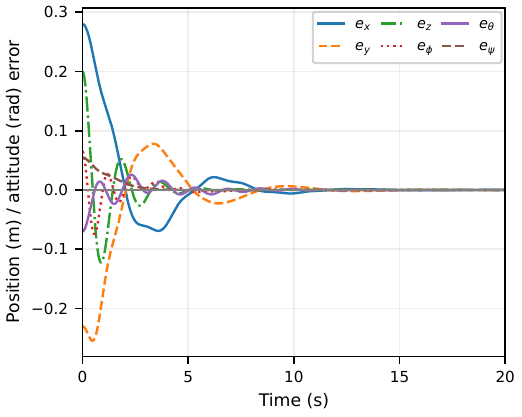}
\par\footnotesize (a) Six configuration errors.
\end{minipage}\hfill
\begin{minipage}[t]{0.49\textwidth}
\centering
\includegraphics[width=\linewidth]{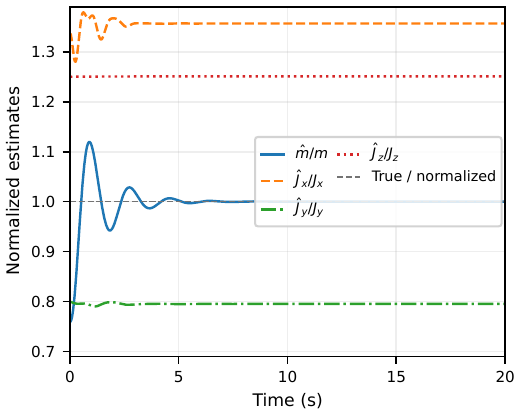}
\par\footnotesize (b) Normalized mass and inertia estimates.
\end{minipage}
\caption{Direct adaptive IDA-PBC under unknown physical mass and diagonal inertia, with nonzero translational viscous drag. No parameter values are identified a priori; the physical values shown in the normalized plots are used only for postprocessing. These plots illustrate Theorem~\ref{th:adaptive_drag}, not the separate drag-free composite theorem.}
\label{fig:sim_adaptive}
\end{figure*}

The adaptive gains are selected for faster altitude regulation while retaining the exact nonlinear control and update structure. For the reported trajectory, the height error remains within $10^{-3}$~m after $7.6$~s, and the Euclidean norm of the six configuration errors remains below $2\times10^{-3}$ (with mixed meter/radian components) after approximately $13.5$~s. These empirical settling values refer to this simulated initial condition, not to a claimed uniform settling-time theorem. Fig.~\ref{fig:sim_adaptive}(a) shows convergence of the configuration errors under simultaneous uncertainty. Fig.~\ref{fig:sim_adaptive}(b) displays $\hat m/m$ and the three effective estimated inertia ratios $\hat J_i/J_i$, where $\hat J_i=1/\hat\alpha_i$. These ratios use the true physical parameters \emph{only for offline plotting}; their computation is not part of the controller. At $t=20$~s, $\|q-q_d\|_2=1.70\times10^{-4}$, $\|\dot q\|_2=2.29\times10^{-4}$, and $\hat m=0.547005\ \mathrm{kg}$. The three inertia estimates are not forced to their physical values, which is consistent with the regulation statement of Theorem~\ref{th:adaptive_drag}. The auxiliary gyroscopic estimates $\hat\kappa_i$ are stored in the accompanying reproducibility data and plotted separately in the supplemental diagnostic file; their convergence to $\kappa_i$ is not asserted. The actual adaptive thrust ranges from approximately $3.89$ to $6.22$~N in this example.

As an additional consistency check, the exact nominal Lyapunov derivative $\dot W_{\rm nom}$ was negative at all numerical checkpoints along the retuned adaptive trajectory, and the energy-derivative cancellation identity was matched to an independent directional finite-difference check. These trajectory checks are not a substitute for the local analytical gain conditions of Theorem~\ref{th:adaptive_drag}. The numerical tests support the practical behavior of the drag-assisted nominal and adaptive controllers for one literature-based parameter set. They do not constitute a hardware experiment or an exhaustive validation of the local theorem, and the drag-free composite law of Section~VI has not been separately simulated here.

\section{Conclusions and Mathematical Scope}
An explicit six-DOF, four-input IDA-PBC matching solution and nondegenerate full-pose hover energy minimum have been preserved. The paper establishes a model-dependent distinction between two settings. With strictly positive translational viscous drag and explicit damping-gain inequalities, the assigned Hamiltonian admits a uniformly positive definite dissipation matrix. A direct, fully nonlinear strictification then supports combined adaptation of constant unknown mass and diagonal rotational inertia parameters without any persistent-excitation requirement. The estimate \eqref{eq:strictW} and its complete derivation specify precisely where the extra position--velocity term enters; the nominal matching equations and assigned Hamiltonian are unchanged. Without viscous drag, the original nominal nonlinear LaSalle argument remains valid, and a composite passivity/prediction-error adaptation law establishes local regulation for simultaneously unknown mass and diagonal rotational inertia. This drag-free theorem uses the original $H_d$ augmented only by parameter-error energies, exact filtered dynamic regressions, and invariant-set recovery of both nominal translational and nominal angular accelerations; no separate persistent-excitation condition or parameter convergence assumption is needed. The new numerical study compares the known-parameter and direct-adaptive controllers with realistic mass and inertia data and a representative positive drag coefficient. Numerical investigation of the separate drag-free composite adaptation law remains a further test to perform.

\bibliographystyle{IEEEtran}
\bibliography{references}
\end{document}